\documentclass[conference]{IEEEtran}

\usepackage{amsmath,amssymb,amsfonts}
\usepackage{amsthm}
\usepackage{graphicx}
\usepackage{cite}
\usepackage{textcomp}
\usepackage{array}
\usepackage{tabularx}
\usepackage{multirow}
\usepackage{makecell}
\usepackage{xcolor}

\usepackage[caption=false,font=normalsize,
labelfont=sf,textfont=sf]{subfig}

\usepackage{algorithm}
\usepackage{algpseudocode}

\usepackage{stfloats}

\begin{document}

\title{Carrier-Frequency Tuning Versus Antenna Placement Optimization in Pinching-Antenna Systems}

\author{
\IEEEauthorblockN{
Saeid Pakravan\IEEEauthorrefmark{1},
Imene Trigui\IEEEauthorrefmark{2},
Wessam Ajib\IEEEauthorrefmark{1}, and
Wei-Ping Zhu\IEEEauthorrefmark{3}
}
\IEEEauthorblockA{
\IEEEauthorrefmark{1}Department of Computer Science, UQAM, Montreal, Canada\\
\IEEEauthorrefmark{2}Department of Applied Sciences, UQAC, Chicoutimi, Canada\\
\IEEEauthorrefmark{3}Department of Electrical and Computer Engineering, Concordia University, Montreal, Canada\\
\{pakravan.saeid, ajib.wessam\}@uqam.ca,
itrigui@uqac.ca, weiping@ece.concordia.ca
}
}

\maketitle

\begin{abstract}
This paper investigates whether carrier-frequency tuning can replace optimal antenna placement in a single-user pinching-antenna system with an arbitrary number of antennas. For a fixed antenna layout, the common carrier frequency is optimized within a prescribed tuning range, and the resulting channel gain is compared with that achieved by globally optimal antenna placement at a reference frequency. Accounting for the frequency dependence of both propagation phases and free-space path loss, we derive sufficient conditions that certify when frequency tuning can or cannot recover the spatially optimized performance. We further characterize the optimal carrier frequency through a one-dimensional optimization problem. Numerical results show that frequency tuning can attain the spatial benchmark even in the presence of residual phase mismatch, with its effectiveness depending on the antenna layout, the number of antennas, and the available tuning bandwidth.
\end{abstract}


\section{Introduction}
\label{sec:introduction}

Pinching-antenna systems (PASS) have recently attracted
considerable attention as a reconfigurable wireless
architecture in which pinching antennas (PAs) can be
deployed at selected locations along a dielectric
waveguide \cite{Ding2025Perspective,Liu2026Architecture,11364174}.
Unlike conventional antenna arrays with fixed element
locations, PASS provide an additional spatial degree
of freedom by allowing PA positions to be adjusted
according to the propagation environment.
This flexibility can enhance the received signal
strength through favorable propagation distances
and coherent signal superposition. Consequently, PA placement
optimization has become an important design problem,
with placement-oriented approaches seeking favorable
antenna configurations at prescribed operating
frequencies \cite{Xu2025Rate, 11626907, 11016750, ref_conference, 11036558}.

Exploiting the spatial flexibility of PASS, however, requires
the ability to reconfigure the physical antenna layout.
When PA positions are fixed, carrier-frequency tuning
offers an alternative means of controlling the relative
phases of the radiated signals. In PASS, these phases
depend on propagation along both the dielectric waveguide
and the free-space links to the user. Adjusting the carrier
frequency can therefore improve coherent signal combination
without relocating the antennas. Nevertheless, frequency
tuning differs fundamentally from independent phase control:
a single frequency variable simultaneously governs all
relative phase differences. Furthermore, frequency tuning
affects free-space path loss as well as propagation phases,
so improved phase alignment does not necessarily translate
into a higher channel gain.

Improving the channel gain of a fixed PA layout is not
equivalent to achieving the gain attainable through globally
optimal PA placement. Although frequency tuning may enhance
the gain relative to that at the reference frequency,
the resulting performance may still fall short of the
spatial optimum. Conversely, attaining the spatial benchmark
does not necessarily require perfect phase alignment, since
the frequency-dependent amplitude scaling can compensate,
at least partially, for residual phase mismatch.
The question is therefore under what conditions
carrier-frequency tuning within a prescribed range can
recover the gain achieved by optimal PA placement.

This paper addresses this question for a single-user PASS
with an arbitrary number of PAs. The globally optimized
channel gain at a reference frequency is adopted as the
spatial benchmark. By exploiting the minimum inter-PA
spacing constraint, we derive bounds on the spatially
optimized gain. Using these bounds and pairwise
propagation-delay differences, we establish sufficient
conditions for successful and unsuccessful replacement
without solving the global PA placement problem.
We further characterize the optimal carrier frequency
through a one-dimensional optimization problem that
accounts for both propagation phases and free-space
path loss. Numerical results illustrate the effects
of the fixed antenna layout, the number of PAs, and
the available tuning bandwidth on the feasibility
of frequency-based replacement.

\section{System Model and Problem Formulation}
\label{sec:system_model}

\begin{figure}[!t]
    \centering
    \includegraphics[width=0.8\linewidth]{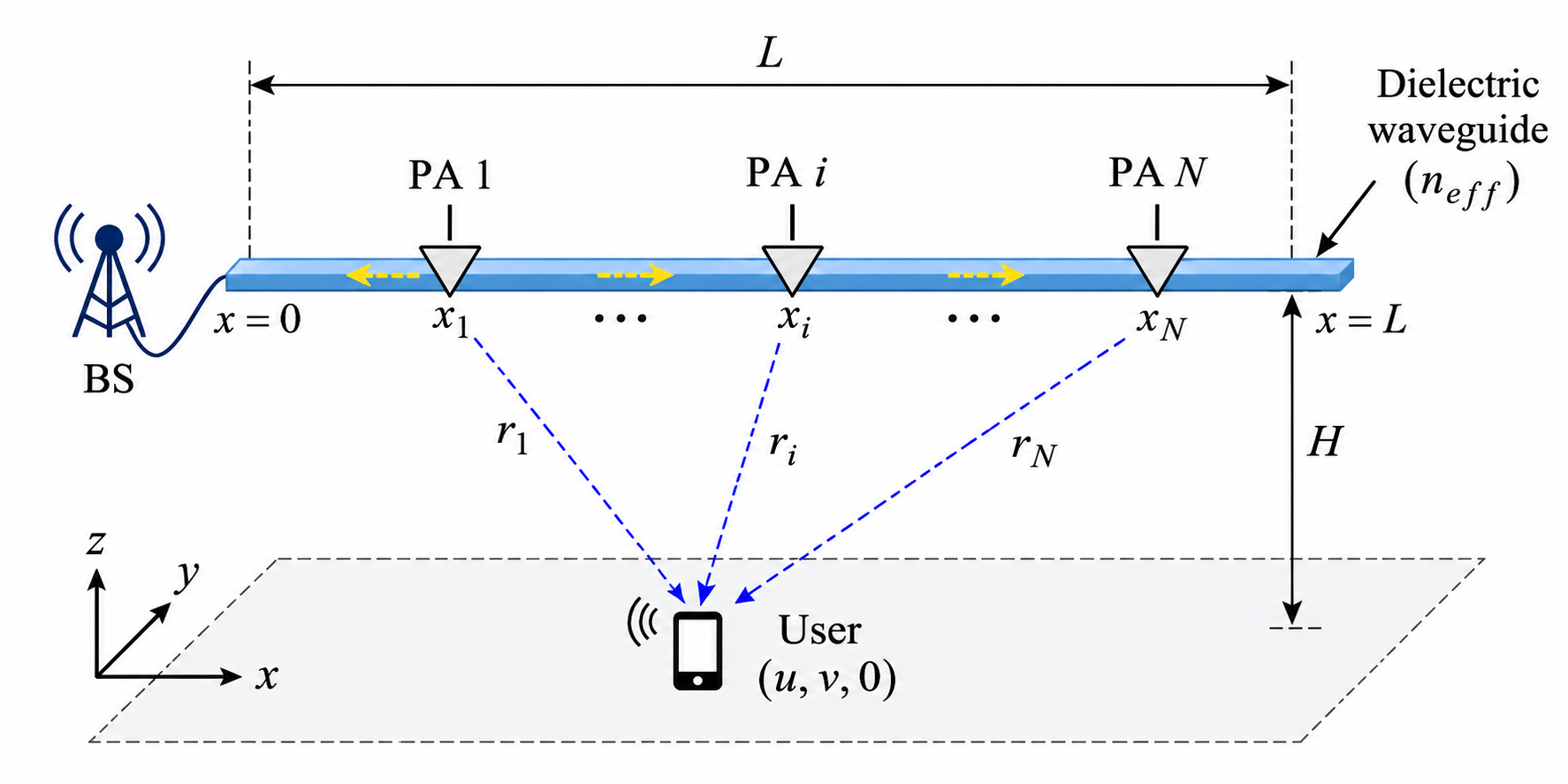}
    \caption{System model of a single-user PASS.}
    \label{fig:system_model}
\end{figure}

As illustrated in Fig.~\ref{fig:system_model},
we consider a single-user PASS with $N$ PAs
deployed along a dielectric waveguide of length
$L$, parallel to the $x$-axis at height $H>0$
and fed at $(0,0,H)$. The user and the $n$th PA
are located at $(u,v,0)$ and $(x_n,0,H)$,
respectively.
Let $\mathbf{x}=[x_1,\ldots,x_N]^{\mathsf T}$ denote
the ordered PA positions. The feasible placement
set is
$
\mathcal{X}_N =
\left\{
\mathbf{x}\in\mathbb{R}^N:
0\le x_1,\;
x_{n+1}-x_n\ge\Delta,\;
x_N\le L
\right\}$,
where the spacing constraint applies to
$n=1,\ldots,N-1$, $\Delta>0$ is the minimum
inter-PA spacing, and $L\ge(N-1)\Delta$.

The free-space propagation distance from a PA
at position $x$ to the user is
\begin{equation}
r(x)=\sqrt{(x-u)^2+d^2},
\qquad
d=\sqrt{H^2+v^2}.
\label{eq:propagation_distance}
\end{equation}
Let $n_{\mathrm{eff}}>1$ denote the effective
refractive index of the waveguide, assumed constant over the tuning range. The effective optical path
length and corresponding phase delay are
\begin{equation}
\ell(x)=n_{\mathrm{eff}}x+r(x),
\qquad
\tau(x)=\frac{\ell(x)}{c},
\label{eq:optical_path}
\end{equation}
where $c$ is the speed of light.

We assume a lossless waveguide and negligible
mutual coupling among the PAs
\cite{Xu2025Rate,10976621}.
The channel coefficient associated with the
$n$th PA at carrier frequency $f$ is
\begin{equation}
h_n(f,x_n)=
\frac{c}{4\pi f r(x_n)}
\exp\left(-j2\pi f\tau(x_n)\right).
\label{eq:individual_channel}
\end{equation}
Under equal power allocation among the $N$ PAs
and a fixed total transmit power, the effective
channel power gain is
\begin{equation}
G_N(f,\mathbf{x})=
\frac{c^2}{16\pi^2 N f^2}
\left|
\sum_{n=1}^{N}
\frac{e^{-j2\pi f\tau(x_n)}}{r(x_n)}
\right|^2.
\label{eq:channel_gain}
\end{equation}

We compare frequency tuning with globally
optimal PA placement at a prescribed reference
frequency $f_0>0$. The spatial benchmark is
\begin{equation}
T_N\triangleq
\max_{\mathbf{x}\in\mathcal{X}_N}
G_N(f_0,\mathbf{x}).
\label{eq:spatial_benchmark}
\end{equation}
For a fixed layout $\mathbf{x}^0\in\mathcal{X}_N$,
the common carrier frequency can vary within
$\mathcal{F}(W)=[f_0-W,f_0+W]$, where
$0\le W<f_0$ is the maximum frequency deviation
from $f_0$.
The frequency-tuning benchmark is defined as
\begin{equation}
F_N^\star(W;\mathbf{x}^0)
\triangleq
\max_{f\in\mathcal{F}(W)}
G_N(f,\mathbf{x}^0).
\label{eq:frequency_benchmark}
\end{equation}
Frequency tuning successfully replaces optimal
PA placement, in terms of channel gain, if
\begin{equation}
F_N^\star(W;\mathbf{x}^0)\ge T_N.
\label{eq:replacement_condition}
\end{equation}
Thus, the comparison involves frequency-only
optimization for a fixed layout and spatial-only
optimization at $f_0$, under identical power
normalization.

For subsequent analysis, let
$a_n=1/r(x_n^0)$, $\tau_n=\tau(x_n^0)$,
and $b_{nm}=\tau_m-\tau_n$ for $n<m$.
Since
$
\ell'(x)=n_{\mathrm{eff}}+
\frac{x-u}{r(x)}
\ge n_{\mathrm{eff}}-1>0,
$
the ordered PA positions imply $b_{nm}>0$.
Expanding the squared magnitude in
\eqref{eq:channel_gain} and using
$\cos(2\theta)=1-2\sin^2\theta$ yields
\begin{equation}
\begin{aligned}
G_N(f,\mathbf{x}^0)
=\frac{c^2}{16\pi^2 N f^2}
\bigg[
&\left(\sum_{n=1}^{N}a_n\right)^2\\
&-4\sum_{n<m}a_na_m
\sin^2(\pi f b_{nm})
\bigg].
\end{aligned}
\label{eq:gain_phase_mismatch}
\end{equation}
This representation separates the frequency-dependent amplitude scaling from the aggregate pairwise phase-mismatch term.

\section{Frequency-Based Replacement Analysis}
\label{sec:analysis}

We derive sufficient conditions for successful
and unsuccessful frequency-based replacement
and characterize the optimal carrier frequency.
The analysis applies to any number of PAs and
any feasible fixed layout $\mathbf{x}^0$.

For notational convenience, define
\begin{equation}
\begin{aligned}
S_N &\triangleq \sum_{n=1}^{N}a_n,\\
Q_N(f) &\triangleq S_N^2
-4\sum_{n<m}a_na_m\sin^2(\pi f b_{nm}),
\end{aligned}
\label{eq:Q_definition}
\end{equation}
where $a_n$ and $b_{nm}$ are defined in
Section~\ref{sec:system_model} and
$0\le Q_N(f)\le S_N^2$. With
$K_N=c^2/(16\pi^2N)$, the frequency-tuning
benchmark becomes
\begin{equation}
F_N^\star(W;\mathbf{x}^0)
=K_N\max_{f\in\mathcal{F}(W)}
\frac{Q_N(f)}{f^2}.
\label{eq:frequency_gain_reformulated}
\end{equation}

\subsection{Bounds on the Spatial Benchmark}

Evaluating $T_N$ generally requires global
optimization over the feasible PA positions.
The following result provides bounds that avoid this optimization.

\textit{Proposition 1 (Spatial Gain Bounds):}
For any feasible reference layout
$\mathbf{x}^{\mathrm{ref}}\in\mathcal{X}_N$,
\begin{equation}
T_N^{\mathrm{ref}}\le T_N\le U_N,
\label{eq:spatial_bounds}
\end{equation}
where
\begin{equation}
T_N^{\mathrm{ref}}
\triangleq G_N(f_0,\mathbf{x}^{\mathrm{ref}})
\label{eq:reference_gain}
\end{equation}
and
\begin{equation}
\begin{aligned}
U_N\triangleq\frac{K_N B_N^2}{f_0^2},\
B_N\triangleq
\sum_{k=1}^{N}
\frac{1}{
\sqrt{d^2+\left((k-1)\Delta/2\right)^2}
}.
\end{aligned}
\label{eq:spatial_upper_bound}
\end{equation}
For $N>1$, $B_N\le N/d$, yielding a tighter
upper bound than that obtained by ignoring
the minimum PA spacing.

\textit{Proof:}
The lower bound follows from the feasibility
of $\mathbf{x}^{\mathrm{ref}}$.
For any feasible placement, let
$\rho_1\le\cdots\le\rho_N$ be the ordered
values of $|x_n-u|$. The $k$ PAs closest
to $u$ lie within an interval of length
$2\rho_k$. The spacing constraint therefore
implies
$2\rho_k\ge(k-1)\Delta$, yielding
\begin{equation}
\sum_{n=1}^{N}\frac{1}{r(x_n)}
\le \sum_{k=1}^{N}
\frac{1}{
\sqrt{d^2+\left((k-1)\Delta/2\right)^2}
}=B_N.
\end{equation}
Applying the triangle inequality to
\eqref{eq:channel_gain} gives
$G_N(f_0,\mathbf{x})\le U_N$ for every
$\mathbf{x}\in\mathcal{X}_N$, completing
the proof. \hfill$\square$

\subsection{Success and Failure Certificates}

The spatial bounds yield sufficient
conditions for certifying replacement
without determining the globally optimal
PA locations.

For each PA pair, define
\begin{equation}
\delta_{nm}(W)\triangleq
\min_{\substack{f\in\mathcal{F}(W)\\
k\in\mathbb Z}}
|fb_{nm}-k|.
\label{eq:phase_distance}
\end{equation}
Since $b_{nm}>0$ and the tuning interval
is centered at $f_0$, this quantity admits
the closed-form expression
\begin{equation}
\delta_{nm}(W)=
\left[
\operatorname{dist}(f_0b_{nm},\mathbb Z)
-Wb_{nm}
\right]_+,
\label{eq:phase_distance_closed}
\end{equation}
where $[z]_+=\max\{z,0\}$ and
$\operatorname{dist}(z,\mathbb Z)
=\min_{k\in\mathbb Z}|z-k|$.
Define
\begin{equation}
\overline Q_N(W)\triangleq
S_N^2-
4\sum_{n<m}a_na_m
\sin^2\!\bigl(\pi\delta_{nm}(W)\bigr).
\label{eq:Q_upper_bound}
\end{equation}

\textit{Proposition 2 (Sufficient Replacement Conditions):}
For any feasible fixed layout $\mathbf{x}^0$,
frequency tuning is guaranteed to fail if
\begin{equation}
{
\frac{K_N\overline Q_N(W)}
{(f_0-W)^2}
<T_N^{\mathrm{ref}}.
}
\label{eq:explicit_failure_test}
\end{equation}
Frequency tuning is guaranteed
to succeed if there exists
$f_c\in\mathcal{F}(W)$ such that
\begin{equation}
{
\frac{Q_N(f_c)}{f_c^2}
\ge\frac{B_N^2}{f_0^2}.
}
\label{eq:constructive_success_test}
\end{equation}

%The two certificates are complementary but not exhaustive: failure of the success test does not imply actual replacement failure, and failure of the failure test does not guarantee successful replacement.

\textit{Proof:}
Since $\sin^2(\pi z)$ depends only on
$\operatorname{dist}(z,\mathbb Z)$ and is
increasing with this distance over $[0,1/2]$,
for every $f\in\mathcal{F}(W)$,
\begin{equation}
\sin^2(\pi f b_{nm})
\ge
\sin^2\!\bigl(\pi\delta_{nm}(W)\bigr).
\end{equation}
Hence, $Q_N(f)\le\overline Q_N(W)$.
Since $f\ge f_0-W>0$ and $Q_N(f)\ge0$,
\begin{equation}
F_N^\star(W;\mathbf{x}^0)
\le
\frac{K_N\overline Q_N(W)}
{(f_0-W)^2}.
\label{eq:frequency_upper_bound}
\end{equation}
Condition \eqref{eq:explicit_failure_test}
therefore implies
$F_N^\star<T_N^{\mathrm{ref}}\le T_N$.
On the other hand,
\eqref{eq:constructive_success_test}
implies
$F_N^\star\ge G_N(f_c,\mathbf{x}^0)
\ge U_N\ge T_N$.
Both claims follow. \hfill$\square$

Proposition 2 provides a failure certificate
without frequency optimization and a success
certificate based on a candidate frequency.
The certificates may be conservative due to
the spatial bounds and the separate bounding
of the frequency-dependent gain terms.
In particular, the individual pairwise phase
mismatches need not attain their minima at
a common frequency. Neither condition is
necessary for its respective outcome.

For $T_N^{\mathrm{ref}}>0$, the bound
$Q_N(f)\le S_N^2$ yields the necessary
condition for successful replacement
\begin{equation}
W\ge
\left[
f_0-S_N
\sqrt{\frac{K_N}{T_N^{\mathrm{ref}}}}
\right]_+.
\label{eq:necessary_bandwidth}
\end{equation}
Thus, insufficient frequency tuning may
preclude replacement even under perfect
phase alignment. No nontrivial lower bound
on $W$ is obtained when the right-hand side
vanishes or when $T_N^{\mathrm{ref}}=0$.

\subsection{Characterization of the Optimal Frequency}

Although Proposition 2 provides sufficient
certificates without solving the
frequency-tuning problem, its exact optimum
can be characterized through a scalar
stationarity condition.

Define
\begin{equation}
\Psi_N(f)\triangleq
fQ_N'(f)-2Q_N(f),
\label{eq:stationary_function}
\end{equation}
where
\begin{equation}
Q_N'(f)=
-4\pi\sum_{n<m}a_na_m b_{nm}
\sin(2\pi f b_{nm}).
\label{eq:Q_prime}
\end{equation}

\textit{Proposition 3 (Global Frequency
Maximizers):}
Let
\begin{equation}
\begin{aligned}
\mathcal{C}_N(W)
={}&\{f_0-W,f_0+W\}\\
&\cup\{f\in(f_0-W,f_0+W):
\Psi_N(f)=0\}.
\end{aligned}
\label{eq:candidate_set}
\end{equation}
Then the globally optimal frequency-tuning
gain is
\begin{equation}
{
F_N^\star(W;\mathbf{x}^0)
=K_N\max_{f\in\mathcal{C}_N(W)}
\frac{Q_N(f)}{f^2}.
}
\label{eq:exact_frequency_optimum}
\end{equation}

%Since $Q_N(f)$ is analytic and $Q_N(0)=S_N^2>0$, $\Psi_N(f)$ is not identically zero. Hence, its roots are isolated, and only finitely many stationary points occur in any compact tuning interval.

\textit{Proof:}
For $f>0$,
\begin{equation}
\frac{d}{df}
\left(\frac{Q_N(f)}{f^2}\right)
=\frac{\Psi_N(f)}{f^3}.
\end{equation}
By continuity and compactness, a global
maximizer exists and must be an endpoint
or an interior stationary point.
Moreover, $\Psi_N(f)$ is analytic and
$\Psi_N(0)=-2S_N^2<0$, so its zeros
are isolated and $\mathcal{C}_N(W)$
is finite. This proves
\eqref{eq:exact_frequency_optimum}.
\hfill$\square$

Proposition 3 provides an exact
one-dimensional characterization of the
frequency optimum, although locating all
interior stationary points may require
numerical root finding. Together with
Propositions 1 and 2, it enables
certification of successful or unsuccessful
replacement and exact evaluation of the
frequency-tuning benchmark.

\section{Numerical Results}
\label{sec:numerical_results}

We evaluate frequency-based replacement for
different fixed PA layouts, numbers of PAs,
and frequency tuning ranges. We set
$f_0=28$ GHz, $L=10$ m, $H=3$ m,
$(u,v)=(5,0)$ m, $n_{\mathrm{eff}}=1.4$,
and $\Delta=\lambda_0/2$, where
$\lambda_0=c/f_0$. We consider
$N\in\{4,8,16\}$ and maximum frequency
deviations of $0\le W\le500$ MHz.
To construct fixed layouts with controlled
phase mismatch, the PA positions satisfy
\begin{equation}
\ell(x_n^0)=\ell(u)+
\left(n-\frac{N+1}{2}\right)
(1+\varepsilon)\lambda_0,
\label{eq:numerical_layout}
\end{equation}
where $\varepsilon$ denotes the relative
deviation of the optical-path difference
between adjacent PAs from $\lambda_0$. Since
$\ell(x)$ is strictly increasing, these
equations uniquely determine the PA
positions in the considered geometry.
All evaluated layouts satisfy the spacing
and waveguide-length constraints.
At $\varepsilon=0$, the PA contributions
are phase-aligned at $f_0$, whereas
$\varepsilon>0$ introduces systematic
phase mismatch. We use the layout obtained with $\varepsilon=0$ as the feasible reference layout $\mathbf{x}^{\mathrm{ref}}$.
The spatial bounds in Proposition 1 are
particularly tight for the considered geometry,
with $10\log_{10}(U_N/T_N^{\mathrm{ref}})
<3.4\times10^{-4}$ dB for all examined
array sizes.
We quantify the frequency-tuning gain
relative to the feasible spatial reference as
$
\Gamma_N(W)\triangleq
10\log_{10}
\frac{F_N^\star(W;\mathbf{x}^0)}
{T_N^{\mathrm{ref}}}.
$ 
By Proposition 1, $\Gamma_N(W)<0$
certifies replacement failure, whereas
$\Gamma_N(W)\ge
10\log_{10}(U_N/T_N^{\mathrm{ref}})$
certifies success.
The frequency-tuning benchmark is evaluated
using Proposition 3.

\begin{table}[t]
\centering
\caption{Certified Replacement Outcomes
at $W=500$ MHz}
\label{tab:replacement_results}
\renewcommand{\arraystretch}{1.1}
\setlength{\tabcolsep}{5pt}
\begin{tabular}{c r r r}
\hline
& \multicolumn{3}{c}{$\Gamma_N(500~\mathrm{MHz})$ (dB)}\\
$N$ & $\varepsilon=1\%$ &
$\varepsilon=2.5\%$ & $\varepsilon=5\%$\\
\hline
4  & $\mathbf{+0.143}$ & $\mathbf{+0.147}$ & $-0.054$\\
8  & $\mathbf{+0.107}$ & $\mathbf{+0.116}$ & $-0.742$\\
16 & $\mathbf{+0.092}$ & $-0.008$ & $-3.752$\\
\hline
\end{tabular}
\\[2pt]
\footnotesize Bold values indicate certified success;
all other entries indicate certified failure.
\end{table}

Table~\ref{tab:replacement_results} shows
that the replacement outcome depends on
both the optical-path mismatch and the
number of PAs.
At $W=500$ MHz, replacement succeeds
for all examined array sizes with
$\varepsilon=1\%$ but fails with
$\varepsilon=5\%$.
For $\varepsilon=2.5\%$, replacement
succeeds with $N=4$ and $N=8$ but fails
with $N=16$.
For the considered layouts, residual phase
differences between adjacent PAs accumulate
across the array, making larger arrays more
sensitive to incomplete phase compensation.
This observation is layout-dependent and
does not imply a universal monotonic
relationship with $N$.

\begin{figure*}[!t]
    \centering
    \includegraphics[width=0.96\linewidth,
height=0.25\linewidth]
    {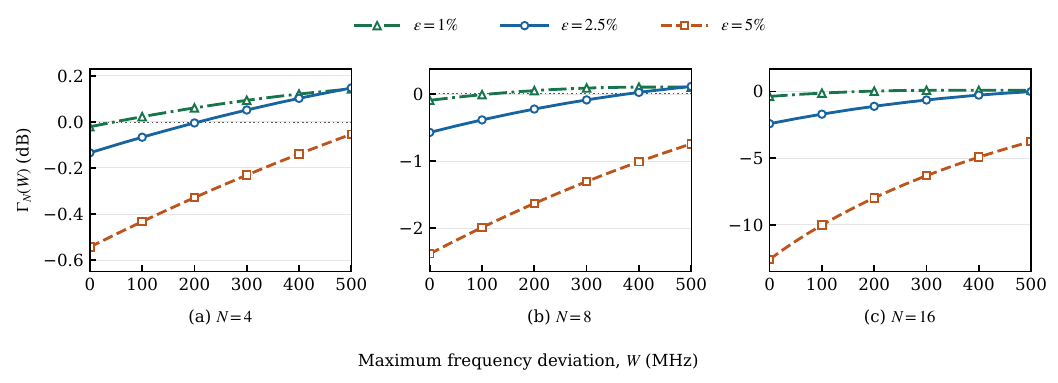}
    \caption{Normalized frequency-tuning gain
    versus maximum frequency deviation for
    different optical-path mismatches.}
    \label{fig:frequency_replacement}
\end{figure*}

Fig.~\ref{fig:frequency_replacement}
illustrates the effect of the available
frequency tuning range.
Increasing $W$ cannot decrease the optimal
frequency-tuning gain, since the feasible
frequency interval expands.
However, the ability to recover the spatial
benchmark depends on the fixed PA layout
and the residual phase mismatch.
For $\varepsilon=1\%$, the gain eventually
saturates, whereas for $\varepsilon=5\%$,
it remains below the spatial reference
throughout the examined tuning range.
Notably, successful replacement does not
necessarily require perfect phase alignment,
since the reduction in free-space path loss
at lower carrier frequencies can compensate
for residual phase mismatch.
These results highlight the dependence of
frequency-based replacement on both the
fixed PA layout and the available frequency
tuning range.

\section{Conclusion}
\label{sec:conclusion}

This paper investigated whether common-carrier
frequency tuning can replace globally optimal
PA placement in a single-user PASS with an
arbitrary number of PAs. Using the minimum
inter-PA spacing constraint, we derived bounds
on the spatially optimized gain and established
sufficient conditions for successful and
unsuccessful replacement. The globally optimal
carrier frequency was characterized through
a scalar stationarity condition and the tuning
interval endpoints. Numerical results showed
that frequency tuning can recover the spatial
benchmark despite residual phase mismatch.
The feasibility of replacement depends on
the fixed PA layout and the available tuning
range, reflecting the combined effects of
propagation phases and frequency-dependent
path loss.

\bibliographystyle{IEEEtran}
\bibliography{references}

	\vfill
	
\end{document}